# Short-Range Correlated Disorder Revealed by X-ray Diffuse Scattering in Magnetoplumbite Gallate Single Crystals

*Hsiu-Kai Yang[1], Benjamin Z. Gregory[1,2], Yorick A. Birkhölzer[1], Mario Brützam[3], Suchismita Sarker[4], Christo Guguschev[3], Darrell G. Schlom[1,3,5], and Andrej Singer[1,5,*]*

*[1]Department of Materials Science and Engineering, Cornell University; Ithaca, NY 14853, USA*

*[2]Department of Physics, Cornell University; Ithaca, NY 14853, USA*

*[3]Leibniz-Institut für Kristallzüchtung, Max-Born-Straße 2, 12489 Berlin, Germany*

*[4]Cornell High Energy Synchrotron Source, Cornell University; Ithaca, NY 14853, USA*

*[5]Kavli Institute at Cornell for Nanoscale Science, Ithaca, NY 14853, USA*

*[*]asinger@cornell.edu*

## Abstract

We investigate crystalline distortions in magnetoplumbite gallate $(Mg,Zr):SrGa_{12}O_{19}$ using three-dimensional X-ray reciprocal-space mapping and structure-factor-based analysis. We report halo-shaped diffuse scattering that is centered around Bragg reflections and varies as a function of reciprocal-space coordinates. For odd $l$, the diffuse scattering intensity is about three times stronger at one-third of the reciprocal lattice points satisfying $h - k = 3n$; for even $l$, it is nearly uniform. Previous crystallography and microscopy revealed displacements of the trigonal-bipyramidal sites of the crystallographic orbit generated by Wyckoff position 4e. We show that these displacements are insufficient to generate the observed pattern of the diffuse scattering: distortions of the 2*d* and 4*f* sites are necessary. Furthermore, displacements that cancel the net polarity of the unit cell show quantitative agreement with the data. The width of the diffuse peaks gives a correlation length of approximately 2.2 unit cells.

# Main text

## Introduction

Conventional X-ray crystallography extracts atomic positions of an average unit cell from the intensities of sharp Bragg reflections. Individual unit cells can deviate from that average through thermal vibrations, chemical substitution, and static local displacements. These distortions scatter X-rays into weak, continuous intensity between the Bragg peaks, known as diffuse scattering [1,2]. As such, diffuse scattering captures the degree and inter-cell correlations of disorder [3]. Uncorrelated disorder produces a featureless diffuse background, the Laue monotonic scattering [1,4]. Correlated disorder instead concentrates the diffuse intensity into narrower features [5]. Short-range order (SRO) [6] — a non-random variation of distortions across neighboring unit cells — is what shapes these features (see Fig. 1). Diffuse scattering, by probing statistically averaged correlations over macroscopic volumes, therefore complements electron microscopy, which resolves individual atoms but samples a small volume [7].

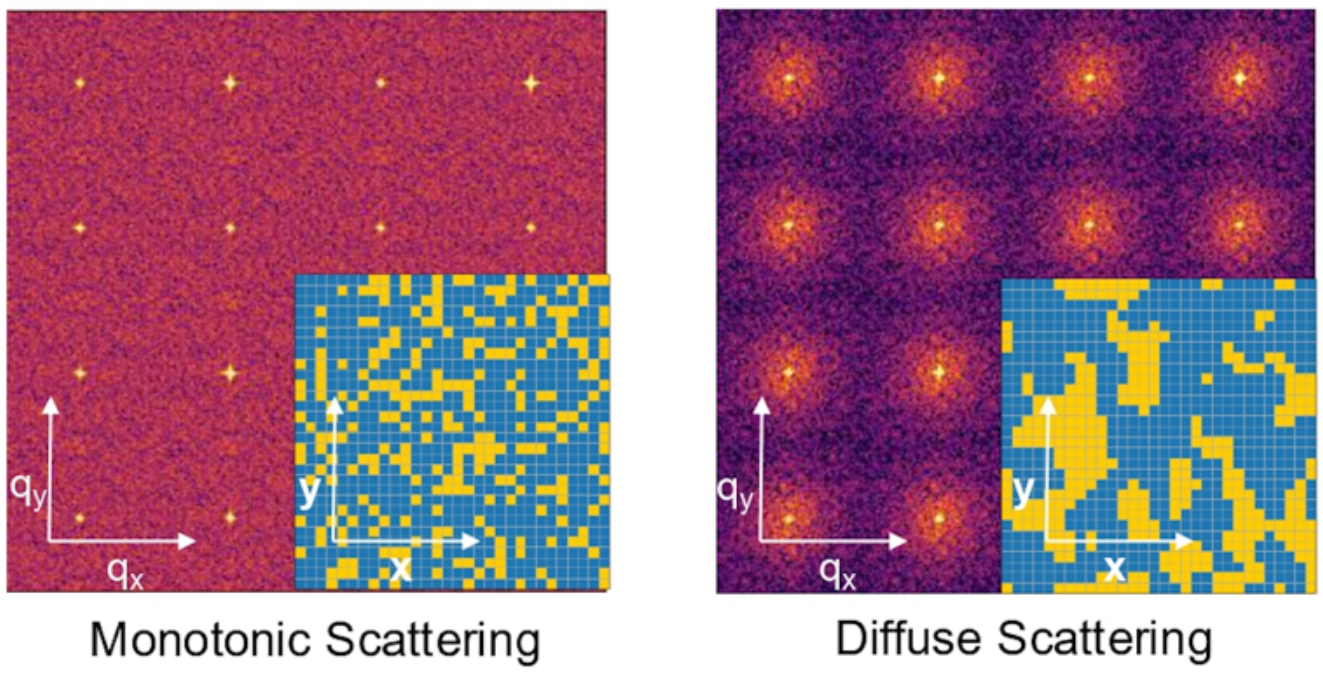

**Figure 1.** Schematic illustration of the effect of spatial correlations on diffuse scattering. Left: Randomly distributed local disorder produces Laue monotonic scattering. Right: Spatially correlated disorder gives rise to structured diffuse scattering around the Bragg reflections. Insets show representative real-space disorder maps, where different colors denote different local disorders.

The magnetoplumbite gallate $(Mg,Zr):SrGa_{12}O_{19}$ (SGMZ) is isostructural to $SrGa_{12}O_{19}$ (space group $P6_3/mmc$), and the addition of $Mg^{2+}$ and $Zr^{4+}$ makes it possible to grow large-diameter single crystals by the top-seeded solution growth method [8,9]. The large size and high structural quality of SGMZ crystals make them promising substrates for high-quality hexaferrite ($BaFe_{12}O_{19}$) film growth [10–14] — a material used in high-frequency devices [14] — and for other hexagonal ferrites [16]. Earlier work reported large displacements of Ga atoms in the trigonal-bipyramidal sites in both $SrGa_{12}O_{19}$ [17,18] and SGMZ [19,20]. Rhode et al. also place Mg and Zr on the 4f sites [20]. Using reciprocal space mapping, we find diffuse halo-shaped scattering around Bragg peaks, consistent with short-range correlated disorder with a correlation length of 2.2 unit cells. To identify atoms that generate the measured diffuse scattering, we develop a structure-factor analysis organized by Wyckoff orbits—the crystallographic orbits belonging to designated Wyckoff positions. The analysis depends solely on the space group and is agnostic to the specific crystal structure. We show that the displacements of trigonal-bipyramidal sites are insufficient to explain the diffuse scattering data: correlated displacements of atoms in the 2*d* and 4*f* orbits, are necessary. Displacements of these cations with no net polarization of the unit cell are consistent with the data.

## Diffuse Scattering Intensity Depends on Reflection Condition

We study a SGMZ substrate with the (001) surface [8,16]. Using synchrotron X-ray scattering and azimuthal rotation around the surface normal, we recorded a continuous reciprocal space volume ranging from $-5$ to $5$ $Å^{-1}$ along the $H$ and $K$ directions and from 0 to 6 $Å^{-1}$ along $L$ [21] (see Appendix A). Here, $H$, $K$ lie in the basal plane, $L$ points along [001], and we use Miller indices throughout. Figures 2a and b show typical two-dimensional slices normal to [001] from the measured three-dimensional reciprocal space volume. The bright Bragg peaks follow the six-fold symmetry of reciprocal lattice points (Figs. 2a,b), as expected. In addition, halo-shaped diffuse scattering intensity surrounds these Bragg peaks. The diffuse scattering indicates the presence of correlated defects within the structure, with comparable correlation lengths along the $a$ and $b$ axes (see Fig. 1).

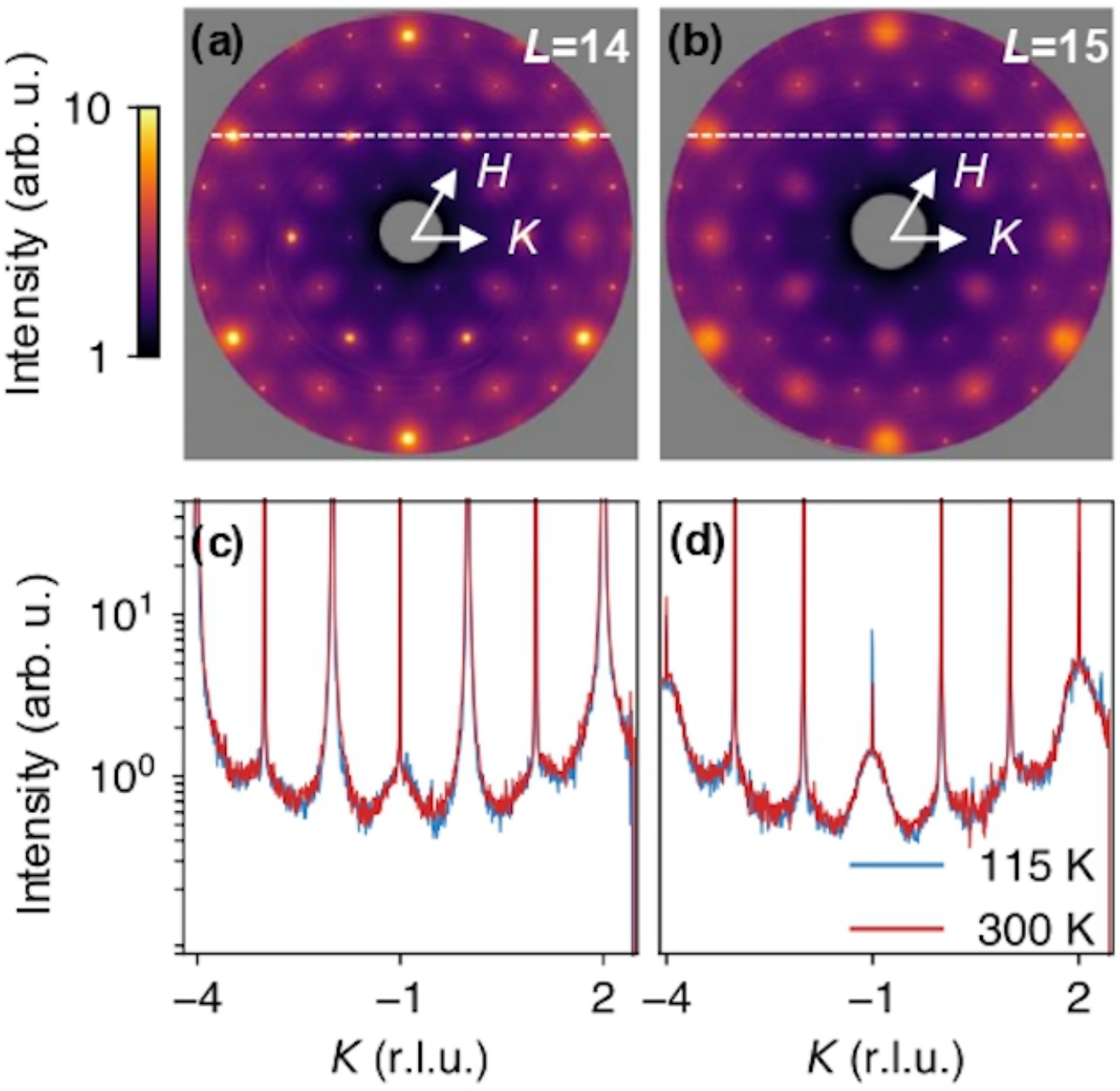

**Figure 2**. Slices of the three-dimensional reciprocal-space map of SGMZ and intensity profiles extracted along

the dashed lines in (a,b). (a) Slice at $L$=14 r.l.u. (b) Slice at $L$=15 r.l.u. (c) Intensity profile along [010] at $H$=2, $L$=14 measured at 115 K and 300 K. (d) Intensity profile along [010] at $H$=2, $L$=15 measured at 115 K and 300 K.

Figures 2c and d show the line profiles taken along $K$ for fixed $(H,L)$=(2,14), and $(H,L)$=(2,15). These profiles show sharp peaks, Bragg peaks from the average structure, and much broader and weaker diffuse scattering peaks. At $L$=14, diffuse scattering appears to be approximately equal at all reflections (Fig. 2c). At $L$=15, the diffuse scattering alternates in intensity, with the diffuse scattering intensity around $2\ 2\ 15$, $2\ \bar{1}\ 15$, and $2\ \bar{4}\ 15$ about 3 times larger than around other reciprocal lattice points (Fig. 2d, compare 2 2 15 with 2 1 15, the latter has a much stronger Bragg peak with tails). The diffraction condition for strong diffuse scattering for odd L is $H - K = 3n$, exactly where the Bragg peaks are weakest. Moreover, the diffuse scattering intensity is higher for $L$=15 than for $L$=14. The analysis through the full reciprocal space shows that $L$=15 is representative of $L$ odd and $L$=14 of $L$ even. Because the intensity of the diffuse scattering does not depend strongly on temperature (Figs. 2c,d), the scattering we observe is not thermal diffuse scattering [Footnote 1]. In the section below we develop a formalism to explain the variation of diffuse scattering with reflection condition.

## Diffuse Scattering from a Disordered Crystal

Consider a crystal built from unit cells that are not all identical. For the unit cell at lattice site $\mathbf{R}_n$, let $F_n(\mathbf{Q}) = \sum_{\mathrm{j}} f_{\mathrm{j}}\,(\mathrm{Q})\, e^{2\pi i \mathbf{Q}\cdot \mathrm{r_j}}$ be the local unit cell structure factor, where $f_j(\mathrm{Q})$ is the form factor of atom $j$ positioned at $\mathrm{r_j}$. The total scattered amplitude is [4]

$$A(\mathbf{Q}) = \sum_n F_n\,(\mathbf{Q})\, e^{2\pi i \mathbf{Q}\cdot \mathbf{R}_n},$$

where $\mathbf{Q} = (H, K, L)$ is the scattering vector with continuous $H$, $K$, and $L$. The local form factor may vary from cell to cell through chemical substitution, partial occupancy, atomic displacement, or any combination of these. Whatever the source of the variation, the part common to every cell produces the Bragg reflections and is what a structure refinement measures; the variation between cells produces diffuse scattering away from Bragg reflections [22].

For a crystal with two types of unit cells in fractions $m_1$ and $m_2$, the diffuse scattering intensity is [23]

$$I_{\mathrm{diff}}(\mathbf{Q}) = m_1 m_2\, |\Delta F_{12}(\mathbf{Q})|^2\, S_{12}(\mathbf{Q}).$$

Here $\Delta F_{12} = F_1 - F_2$ is the scattering contrast between the two distinct unit cell structure factors, and $S_{12}(\mathbf{Q}) = \sum_n C_n^{12}\, e^{2\pi i \mathbf{Q}\cdot \mathbf{R}_n}$ is the Fourier transform of the correlation $C_n^{12}$ between the two cells separated by $\mathbf{R}_n$. For purely chemical disorder, the $C_n^{12}$ are the Warren–Cowley short-range-order parameters [24,4]. The width of $S(\boldsymbol{\kappa})$ is inversely related to the characteristic correlation length of the defects in the crystal $C_{12}$. Narrower diffuse features correspond to longer-range correlations.

With more than two configurations, the diffuse scattering intensity depends on $\Delta F_{\mu\nu} = F_\mu - F_\nu$ for variants $\mu$ and $\nu$, and $S_{\mu\nu}$ for the corresponding pair correlation function,

$$I_{\text{diff}}(\mathbf{Q}) = \sum_{\mu<\nu} m_\mu \, m_\nu \, |\Delta F_{\mu\nu}(\mathbf{Q})|^2 \, S_{\mu\nu}(\mathbf{Q}).$$

Because $\mathbf{R}_n$ are lattice vectors, $S_{\mu\nu}(\mathbf{G} + \boldsymbol{\kappa}) = S_{\mu\nu}(\boldsymbol{\kappa})$, where $\mathbf{G} = (h, k, l)$ are reciprocal lattice vectors with integer $h$, $k$, and $l$, and $\boldsymbol{\kappa} = \mathbf{Q} - \mathbf{G}$. The correlation function is periodic with the reciprocal lattice and is the same around every reciprocal-lattice point. Evaluating the diffuse scattering close to the reciprocal lattice point allows us to approximate for small $\boldsymbol{\kappa}$

$$I_{\text{diff}}(\mathbf{G} + \boldsymbol{\kappa}) = \sum_{\mu<\nu} m_\mu \, m_\nu \, |\Delta F_{\mu\nu}(\mathbf{G})|^2 \, S_{\mu\nu}(\boldsymbol{\kappa}).$$

## Symmetry Constraints on the Diffuse Scattering Intensity

To obtain reflection-dependent diffuse scattering intensity, we organize the scattering contrast, $\Delta F_{\mu\nu}(\mathbf{Q})$, by Wyckoff orbits. Splitting the unit cell structure factor into sums over Wyckoff orbits of all atoms yields $F_n(\mathbf{Q}) = \sum_\alpha F_n^{(\alpha)}(\mathbf{Q})$ and $\Delta F_{\mu\nu}^{(\alpha)} = F_\mu^{(\alpha)} - F_\nu^{(\alpha)}$, where $F_n^{(\alpha)}(\mathbf{Q})$ sums scattering amplitude from one atom type in orbit $\alpha$. We will investigate the diffuse scattering for each individual Wyckoff orbit $\alpha$ by distorting atoms in that orbit. Some of these distortions will be symmetry-preserving and some symmetry-breaking. The latter will generate diffuse scattering at reciprocal lattice points where Bragg intensity is forbidden in the space group. We define

$$I_{\text{diff}}^{(\alpha)}(\mathbf{G} + \boldsymbol{\kappa}) = \sum_{\mu<\nu} m_\mu \, m_\nu \left|\Delta F_{\mu\nu}^{(\alpha)}(\mathbf{G})\right|^2 S_{\mu\nu}^{(\alpha)}(\boldsymbol{\kappa}), \qquad (1)$$

which describes diffuse scattering that originates from displacements of a specific orbit while distortions in all other orbits are absent. This expression also holds if the distortions between different orbits are uncorrelated. By analyzing Wyckoff orbits separately, we will investigate how the diffuse scattering changes with reciprocal lattice vector $\mathbf{G}$, purely based on the space group symmetry. The approach is related to non-characteristic orbits, whose eigensymmetry exceeds that of the average crystal [25].

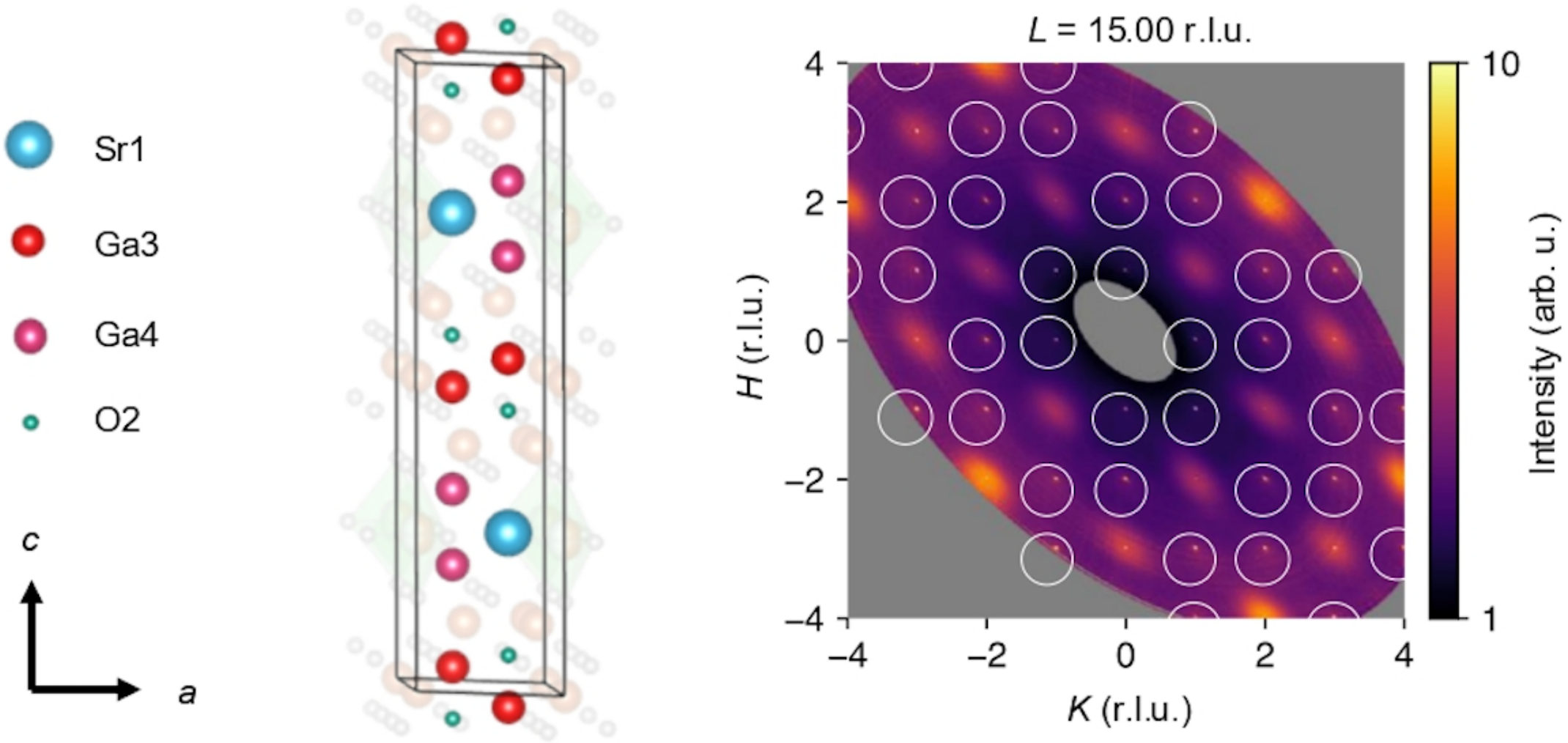

**Figure 3.** Illustration of the effect of reflection conditions on diffuse scattering. Sr1, Ga3, Ga4, and O2 are the atomic sites that occupy the 2*d* and 4*f* sites and satisfy the reflection conditions at the circled peaks in the reciprocal space slice at $L$ = 15 r.l.u.

## The trigonal-bipyramidal site produces no *h* or *k* dependence in the diffuse scattering

SGMZ crystallizes in space group $P6_3/mmc$ [8] with Ga2 occupying the two trigonal-bipyramidal sites (Fig. 3). Because these Ga2 sites are displaced along the $c$ direction, we begin our analysis by calculating the diffuse scattering for correlated displacements of Ga2. Although the displacements of Ga2 in the bipyramidal sites vary from unit cell to unit cell, the average structure of $SrGa_{12}O_{19}$ has been successfully described with four atoms in the 4*e* orbit at $x = y = 0$ and $z = 0.25 - \delta$, $z = 0.25 + \delta$, $z = 0.75 - \delta$, and $z = 0.75 + \delta$, each with an occupancy of one half [17,18]. To calculate diffuse scattering, we use two atoms positioned at $z = 0.25 + \sigma_{\mu,1}\delta$ and $z = 0.75 + \sigma_{\mu,2}\delta$. Here $\mu = (\sigma_{\mu,1}, \sigma_{\mu,2})$ is a pair of Ising-like pseudospins $\sigma_i = \pm 1$ that vary from unit cell to unit cell. The approach is equivalent to starting with two atoms in the 2b site at $z = 0.25$ and $z = 0.75$, and displacing them by $\sigma_i \delta$, consistent with electron microscopy in SGMZ [19]. The structure factor is

$$F_{\mu}^{(2b)}(\mathbf{Q}) = f \left[ e^{2\pi i l \left( \frac{1}{4} + \sigma_{\mu,1} \delta \right)} + e^{2\pi i l \left( \frac{3}{4} + \sigma_{\mu,2} \delta \right)} \right],$$

where $f$ is the atomic form factor of Ga2. The two terms in the bracket differ by the phase $e^{i\pi l} = (-1)^l$. Because $\sigma = \pm 1$, and cosine is even while sine is odd, each displaced term factors as $e^{2\pi i l \sigma \delta} = \cos(2\pi l \delta) + i\sigma \sin(2\pi l \delta)$. The cosine part is the same in every cell, whereas the sine part changes sign with the pseudospin. Therefore, the structure factor separates into a term independent of the pseudospins, which contributes to the Bragg intensity, and a term that depends on them, which produces the diffuse scattering. Defining $\Delta\sigma_{\mu\nu,j} =$

$\sigma_{\mu,j} - \sigma_{\nu,j}$, the diffuse scattering $I_{\text{diff}}^{(\alpha)}$ (Eq. 1) scales with

$$|\Delta F_{\mu\nu}^{(2b)}(\mathbf{G})|^2 = f^2 \sin^2(2\pi l\delta)\, |\Delta\sigma_{\mu\nu,1} + (-1)^l \Delta\sigma_{\mu\nu,2}|^2 \qquad (2).$$

The sine pre-factor grows as $l^2$ for small $l\delta$, because $\sin^2(2\pi l\delta) \approx (2\pi l\delta)^2$, as expected for displacive disorder ($\mathbf{G} = (h, k, l)$). It also scales with $\delta^2$ for small $\delta$ and vanishes for $\delta = 0$, which returns the crystal to perfect order.

Each cell adopts one of four configurations of the pairs of pseudospins $\mu = (\sigma_{\mu,1}, \sigma_{\mu,2})$: $(++)$, $(--)$, $(+-)$, and $(-+)$. We will call the former two polar and the latter two antipolar. The six pairs $\mu\nu$ fall into three classes: antipolar–antipolar, polar–polar, and polar–antipolar. Table I lists the resulting $|\Delta F_{\mu\nu}^{(2b)}(\mathbf{G})|^2$ at even and odd $l$. At odd $l$, the diffuse scattering is strongest for antipolar–antipolar pairs; at even $l$, it is strongest for polar-polar pairs. The Bragg peak is absent for odd $l$ for the 2*b* orbit [26]. So is the diffuse scattering for polar-polar pairs. The antipolar class does not and is largest exactly there. Importantly, no entry depends on $h$ or $k$. This is intuitive: with $x = y = 0$ for both sites, no $h$ or $k$ dependence can emerge. Distortions only at the bipyramidal sites are therefore inconsistent with the variation of the diffuse intensity with $h$ and $k$ in the data (Fig. 2d), and disorder on other sites must be present.

## Correlated distortions of atoms in 2*d* and 4*f* orbits are consistent with measured diffuse scattering intensities

To rationalize the measured diffuse scattering with a maximum for $l$ odd and $h - k = 3n$ with integer $n$, we consider orbits whose sites occupy different in-plane positions $x$ and $y$. That eliminates 2*a* (Ga1), 2*b* (Ga2), and 4*e* (O1), because $x = y = 0$ for all these sites, and leaves 2*d* (Sr1), 4*f* (Ga3, Ga4, O2), 6*h* (O3), and 12*k* (Ga5, O4, O5). Because the in-plane coordinates of 6*h* and 12*k* are free parameters [26], they are unlikely to produce the $h - k = 3n$ pattern. The argument leaves 2*d* and 4*f* as candidates to explain the diffuse scattering data.

Consider the 2*d* orbit at $(1/3, 2/3, 3/4)$ and $(2/3, 1/3, 1/4)$. Similar to the analysis in the previous section, we displace the atoms along $z$ by $\sigma_i\delta$. The variation of pseudospins from unit cell to unit cell generates disorder and diffuse scattering. The analysis leading to Eq. (2) here yields

$$\left|\Delta F_{\mu\nu}^{(2d)}(\mathbf{G})\right|^2 = f^2 \sin^2(2\pi l\delta)\left[\Delta\sigma_{\mu\nu,1}\Phi_1 + (-1)^l \Delta\sigma_{\mu\nu,2}\Phi_2\right]^2, \qquad (3)$$

where $\Phi_1 = e^{2\pi i(2h+k)/3}$ and $\Phi_2 = e^{2\pi i(h+2k)/3}$ are the phases of the two columns of sites, set by their in-plane coordinates x and y. Since $(2h + k) - 3h = k - h$ and $(h + 2k) - 3k = h - k$, the two phases reduce to $\Phi_1 = e^{-2\pi i(h-k)/3}$ and $\Phi_2 = e^{+2\pi i(h-k)/3}$. At odd $l$, the bracket in (3) is $4|\Phi_1 + \Phi_2|^2 = 16\cos^2(2\pi(h - k)/3)$ for antipolar–antipolar, $4|\Phi_1 - \Phi_2|^2 = 16\sin^2(2\pi(h - k)/3)$ for polar–polar, and 4 for polar–antipolar pairs. At even $l$, the sum and the difference exchange: the bracket is $4|\Phi_1 - \Phi_2|^2 = 16\sin^2(2\pi(h - k)/3)$ for antipolar–antipolar, $4|\Phi_1 + \Phi_2|^2 = 16\cos^2(2\pi(h - k)/3)$ for polar–polar, and 4 for polar–antipolar pairs. Table I lists the resulting intensities. For odd $l$, the antipolar-antipolar class is largest at $h - k = 3n$, four times larger than at $h - k = 3n \pm 1$. The polar-polar class generates no diffuse scattering at $h - k = 3n$, and has a large signal at $h - k = 3n \pm 1$. Because the data for odd $l$ show diffuse scattering that is at least 3 times higher at $h - k = 3n$ than at $h - k = 3n \pm 1$, we conclude that (1) structure factors computed from distortions of the 2*d* site are consistent with the data and (2) the antipolar-antipolar configurations are the dominant distortion motifs. Notably, the average structure generates no Bragg peak at $h = k$.

**Table I.** $|\Delta F_{\mu\nu}|^2$ for the three classes of configuration pair, in units of $f^2\sin^2(2\pi l\delta)$. $\mu\nu = AA$: antipolar-antipolar, $\mu\nu = PP$: polar-polar, and $\mu\nu = AP$: antipolar-polar. The 2*b* orbit has no dependence on $h - k$. For the 2*d* orbit, the two column phases obey $|\Phi_1|^2 = |\Phi_2|^2 = 1$, $|\Phi_1 + \Phi_2|^2 = 4\cos^2(2\pi(h - k)/3)$ and $|\Phi_1 - \Phi_2|^2 = 4\sin^2(2\pi(h - k)/3)$; $|\Phi_1 + \Phi_2|^2 = 4$ at $h - k = 3n$ and $|\Phi_1 + \Phi_2|^2 = 1$ at $h - k = 3n \pm 1$; $|\Phi_1 - \Phi_2|^2 = 0$ at $h - k = 3n$ and $|\Phi_1 - \Phi_2|^2 = 3$ at $h - k = 3n \pm 1$.

| **Orbit, $\alpha$** | $l$ | $h - k$ | $\lvert\Delta F_{AA}^{(\alpha)}(\mathbf{G})\rvert^2$ | $\lvert\Delta F_{PP}^{(\alpha)}(\mathbf{G})\rvert^2$ | $\lvert\Delta F_{AP}^{(\alpha)}(\mathbf{G})\rvert^2$ |
| --- | --- | --- | --- | --- | --- |
| 2*b* | odd | any | 16 | 0 | 4 |
| 2*b* | even | any | 0 | 16 | 4 |
| 2*d* | odd | $3n$ | 16 | 0 | 4 |
| 2*d* | odd | $3n \pm 1$ | 4 | 12 | 4 |
| 2*d* | even | $3n$ | 0 | 16 | 4 |
| 2*d* | even | $3n \pm 1$ | 12 | 4 | 4 |

A similar result holds for the 4*f* orbit, whose four sites are worked out in Appendix B. The contrast between $h - k = 3n$ and $h - k = 3n \pm 1$ at odd $l$ is largest there, and equal to four, when the four sites displace as two antipolar pairs; every other arrangement makes it smaller. Because each cell with antipolar pairs carries no net dipole, the measured pattern is consistent with displacements of 4*f* sites with no net polarization of the unit cell.

So far, we considered displacements from ideal atomic positions. The whole analysis translates directly to correlated substitutional disorder, where pseudospins will denote not the displacements but the atomic type, say $\sigma = +1$ for Ga and $\sigma = -1$ for Mg or Zr. The only difference will be visible in the pre-factor, which for displacements increases with $l$ as $\sin^2(2\pi l\delta)$. For substitutional disorder, the pre-factor depends on the difference of atomic form factors, which is highest at $\mathbf{G} = 0$ and decreases with increasing modulus of $\mathbf{G}$ as both atomic form factors approach zero.

## Direct calculation of diffuse scattering from explicit realizations of distorted crystals

The description so far treats one Wyckoff orbit at a time. If distortions in multiple Wyckoff orbits coexist and are correlated, interference terms will modify the diffuse intensity. To include the interference, we compute an ensemble of explicit realizations of a disordered crystal using the Metropolis algorithm [27,28]. An average of diffraction intensities of these realizations forms the Bragg peaks and the diffuse scattering profile.

Consider a grid of unit cells with configurations $\mu$ denoting a set of pseudospins that captures the distortion of that unit cell. We couple nearest-neighbor cells through the Potts Hamiltonian E with interaction $J$ [29,30]

$$E = -\frac{J}{2} \sum_{i} \sum_{j \in \mathrm{NN}(i)} \delta_{\boldsymbol{\sigma}_i, \boldsymbol{\sigma}_j},$$

where $\mathrm{NN}(i)$ denotes the set of nearest neighbors of unit cell $i$, and the Kronecker delta is 1 for identical vector configurations and 0 otherwise. The energy penalty arises whenever neighboring cells differ, independent of the actual distortions. The Metropolis algorithm generates a sequence of configurations that sample the Boltzmann distribution. Specifically, at each iteration, the algorithm attempts a trial move by changing the configuration of a randomly selected unit cell to a different state. It accepts the trial switch with probability $P = \min\left(1,\ e^{-\Delta E/k_B T}\right)$. The acceptance probability is one for trial moves that lower the energy and equals $e^{-\Delta E/k_B T} < 1$ for trial moves that increase the energy.

Writing $L_\mu(\mathbf{Q}) = \sum_n e^{2\pi i \mathbf{Q} \cdot \mathbf{R}_n}$ for the sum over the cells in configuration $\mu$, the scattering amplitude and intensity of the whole crystal are

$$F(\mathbf{Q}) = \sum_{\mu} F_\mu(\mathbf{Q}) \, L_\mu(\mathbf{Q}), \qquad I(\mathbf{Q}) = |F(\mathbf{Q})|^2.$$

The grid is finite (here $200 \times 200 \times 200$), and its sharp boundary adds truncation fringes to the calculated diffraction intensity. To reduce these edge effects, we apply a Tukey window [31]. Each simulation averages the intensities of 20 independent realizations (Supplemental Material, Note S1). In evaluating $F_\mu$ the pseudospins displace the sites or substitute the sites with different atoms; the two mechanisms differ only through $F_\mu$.

We choose the sign of the interaction $J$ based on experimental data: the measured diffuse scattering forms broadened peaks centered on the Bragg positions, suggesting ferrodistortive correlations with positive $J$. A negative $J$, favoring antiferrodistortive correlations, would shift the diffuse intensity toward the Brillouin-zone boundaries, between neighboring Bragg reflections, inconsistent with our data. We adjust the value of $J/k_BT$ to match the width of the diffuse scattering to the experimentally determined width.

## Correlated Ga2 and Ga4 displacements reproduce the measured intensities

In the simulations, we always displace Ga2, consistent with microscopy in SGMZ [19]. To narrow the range of simulations, we assume that displacements of other atoms are correlated with displacements of Ga2. Because Ga4 in the 4*f* site is closest to Ga2, we first analyze the diffuse scattering for coexisting Ga2 and Ga4. For the Ga4 atom in the 4*f* orbit, we restrict the simulation to the four configurations in which both site pairs are antipolar: (+,-,+,-), (-,+,-,+), (+,-,-,+), and (-,+,+,-), following the pseudospin convention defined in Appendix B.

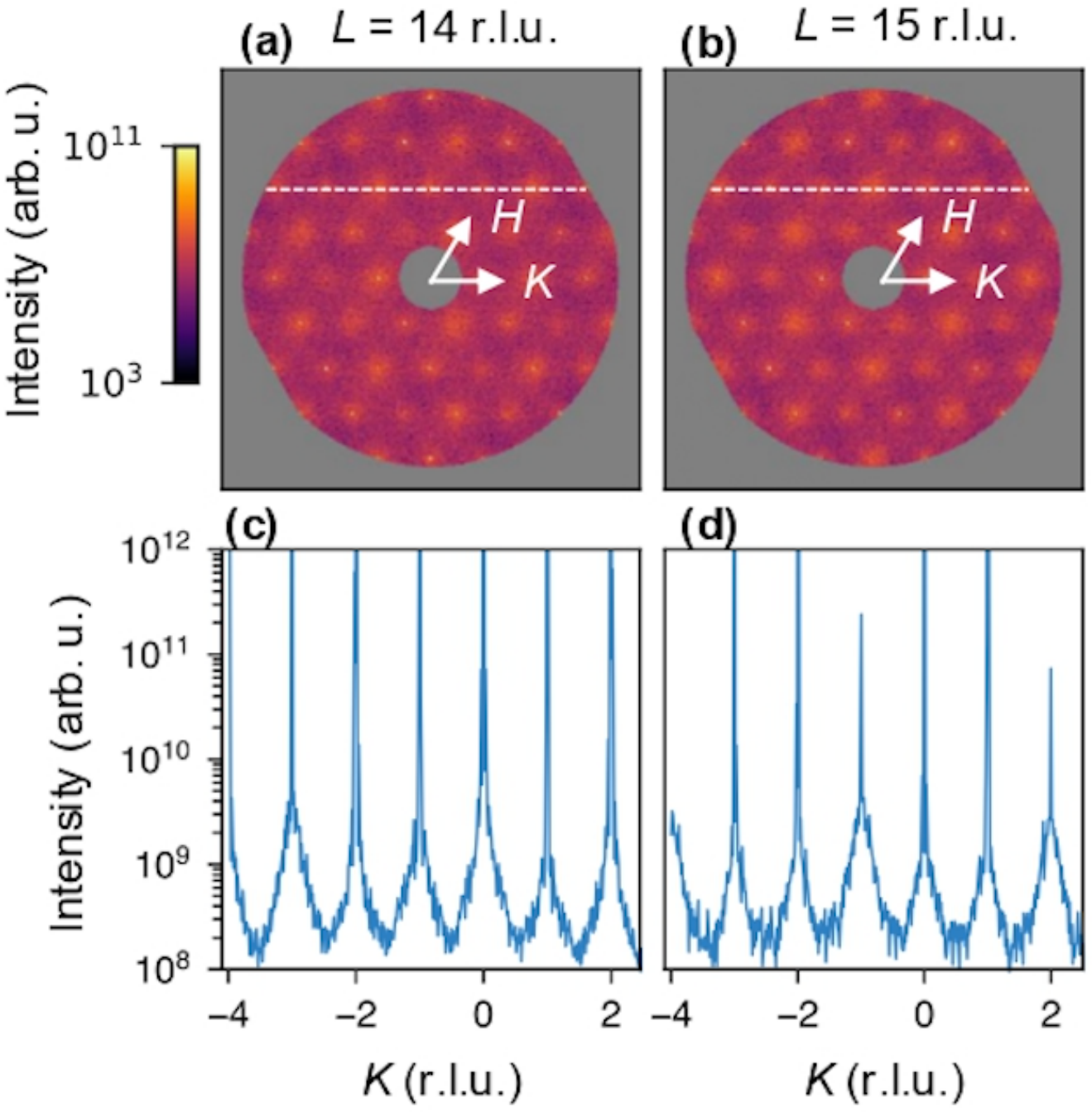

**Figure 4.** (a) Simulated two-dimensional reciprocal-space slice at $L = 14$ and (b) at $L = 15$. Panels (c) and (d) show the corresponding one-dimensional simulated intensity profiles along [010] at $H=2$, $L=14$ and [010] at $H=2$, $L=15$, respectively.

Figure 4 shows the 2D and 1D simulations incorporating correlated Ga2 displacements and the four antipolar Ga4 configurations defined above. We applied fractional z-coordinate shifts of 0.0141 and 0.0020 to the Ga2 and Ga4 Wyckoff positions, corresponding to displacements of 0.3253 Å and 0.0461 Å, respectively. The two-dimensional simulations (Figs. 4a,b) show similar diffuse scattering patterns as the experimental data. The intensity profiles in Figs. 4c,d show enhanced diffuse intensity at $2\,\overline{4}\,15$, $2\,\overline{1}\,15$, and $2\,2\,15$, while the diffuse intensity is nearly uniform in the $L = 14$ plane, consistent with the experimental data. At odd $L$, the simulated diffuse intensity at reflections satisfying $h - k = 3n$ is approximately 2.6 times that at reflections satisfying $h - k = 3n \pm 1$. This ratio is lower than the value of 4 expected for the isolated antipolar 4*f* contribution, due to interference between the coexisting Ga2 and Ga4 displacements.

Although Sr1, O2, Ga3, and Ga4 share the same reflection conditions, their simulated diffuse scattering patterns differ when applied in addition to Ga2 displacements (see Fig. S1). At the $L = 15$ plane, the diffuse scattering patterns are similar. Nevertheless, at the $L = 14$ plane, displacing Sr1 and O2 produces different diffuse intensities at specific reflections, such as $2\ \bar{4}\ 14$, $2\ \bar{1}\ 14$, and $2\ 2\ 14$. We attribute these intensity differences to constructive (positive) and destructive (negative) interference due to coexisting Ga2 displacements. Although we cannot unambiguously determine which atoms in the 2*d* and 4*f* orbits are distorted, we argue that Ga4 is the most plausible atom to displace cooperatively with Ga2: (1) numerical simulations at $L=14$ are most consistent with the data and (2) Ga4 is closest to the displaced Ga2 in the trigonal-bipyramidal site. K. P. Harikrishnan et al. have reported large off-center displacement of Ga2 atoms by using multislice ptychography [19]. In contrast, the displacement of the Ga4 atoms is significantly smaller and is more challenging to observe in electron ptychography. In our simulations, the Ga4 displacements ($\Delta z = 0.0020$) needed to generate agreement with the data are approximately seven times smaller than those of Ga2 ($\Delta z = 0.0141$).

The full width at half maximum (FWHM) of the simulated diffuse scattering intensity is approximately 0.45 reciprocal lattice units, in good agreement with the experimental value (Fig. 5). The inverse of this width, $1/0.45 \approx 2.2$ unit cells (13 Å), gives the *correlation length in the basal plane*.

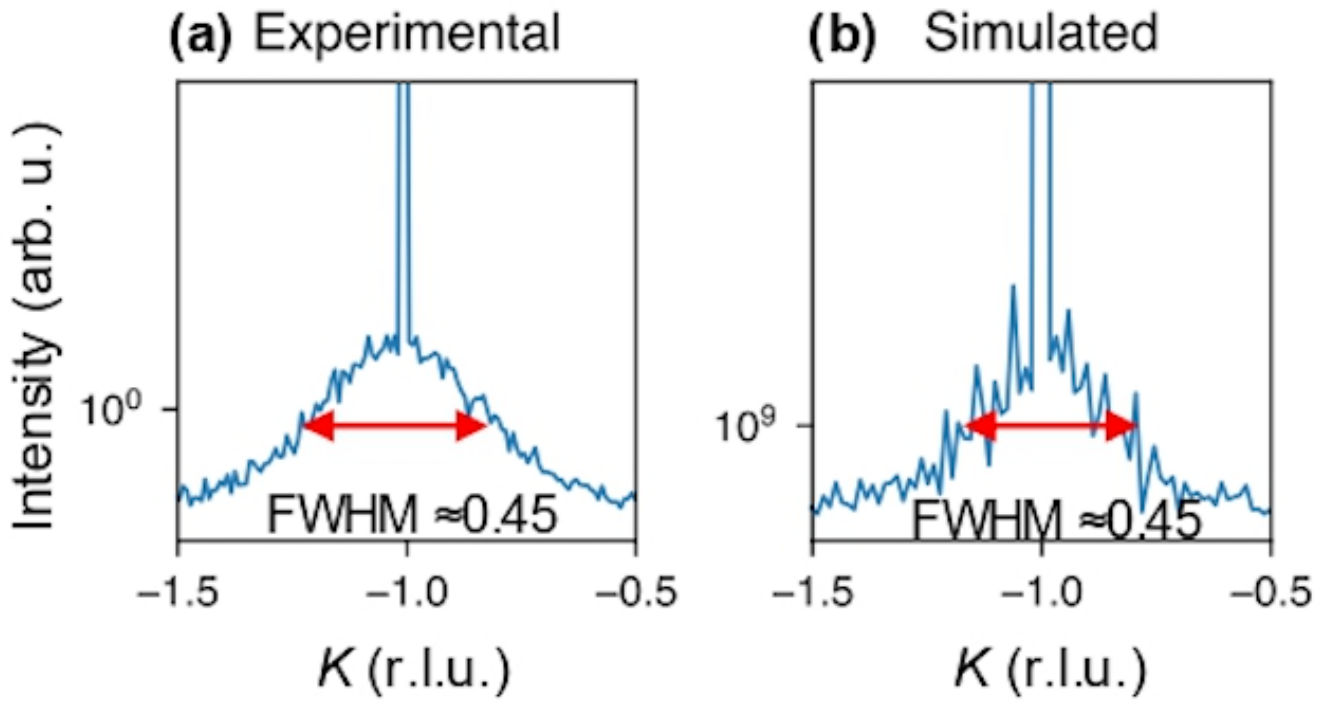

**Figure 5.** Zoomed-in intensity profiles and FWHM analysis along [010] at $H=2$, $L=15$ from (a) experimental data and (b) simulation.

For the substitutional model, Mg and Zr occupy Ga sites at the nominal composition $Sr_{1.03}Ga_{10.81}Mg_{0.58}Zr_{0.58}O_{19}$: approximately 10% of the Ga sites are substituted by Mg and Zr.

To investigate if these substitutional defects form clusters, we performed a series of simulations analogous to those used for modeling displacement-induced diffuse scattering. Here, Mg and Zr atoms were substituted for 10% of Ga atoms at 2*d* or 4*f* sites instead of displacing Ga4 atoms while maintaining Ga2 displacements (see Fig. S2). As expected from the Wyckoff site analysis, the simulated diffuse scattering reproduces the overall features of the experimental patterns and follows the same reflection condition dependence. Therefore, both clustered substitutions and correlated atomic displacements are plausible contributors to the observed diffuse scattering. As noted above, the displacive and chemical disorder have different dependence on $\mathbf{G} = (h, k, l)$: the displacive contrast grows with $l$, whereas the chemical contrast falls with $|\mathbf{G}|$. In our data, the diffuse intensity increases with $l$, indicating the displacive disorder of the 4*f* and 2*d* sites (likely Ga4) is the dominant disorder in the system [32] (see Fig. S3).

## Sharp intensity at a forbidden reflection

By calculating the structure factor of SGMZ, we confirm that the peaks at $h=k$, $l=2n+1$ are forbidden, which aligns with the general condition of International Tables for Crystallography. Still, in addition to the strong diffuse scattering intensity, the data show a sharp Bragg peak at the $2\ 2\ 15$ reciprocal lattice point. The simulations do not reproduce this peak: the weak sharp peak at 2 2 15 in Fig. 4d arises from the finite size of the simulated crystal and weakens as the grid grows. We hypothesize that the peak in the data arises from algebraic correlations [33], whose slowly decaying tails generate sharp peaks that mimic long-range order.

## Conclusions

We report correlated disorder in SGMZ that generates diffuse scattering that concentrates around Bragg reflections and varies in intensity across reciprocal space. We use Wyckoff orbit analysis and Metropolis algorithm simulations to show that displacements of the trigonal-bipyramidal Ga alone cannot account for the measured pattern. Correlated displacements on the 2*d* and 4*f* orbits reproduce it, most plausibly involving Ga4 in the 4*f* orbit due to proximity to the displaced trigonal-bipyramidal Ga site. The measured intensity ratio at odd $l$ further suggests that the paired displacements within a cell are antipolar rather than polar. Therefore, each unit cell carries no net dipole, and we do not expect the SGMZ substrate to impose a polar bias on an overgrown film. From the width of the diffuse peaks, we obtain a correlation length of 2.2 unit cells, about 13 Å in the basal plane. The analysis presented here transfers to any crystal structure. With the increased availability of large reciprocal space mapping at synchrotron sources, we anticipate the analysis will be useful in identifying the Wyckoff orbits whose displacement or substitution results in the observed diffuse scattering intensity distribution.

**Footnote 1:** To investigate thermal diffuse scattering, we conducted two measurements: one at 115 K and one at 300 K. Because we used a cryojet, we use the Bragg peak position as a thermometer to confirm cooling occurred. The Bragg-peak position shifts from $L$=13.957 at 115 K to $L$=13.944 at 300 K. This relative reciprocal-space shift of approximately 0.099% is consistent with the expected $c$-axis thermal expansion of 0.102% over the same temperature range [34], confirming the thermal expansion of SGMZ (see Fig. S4). Furthermore, the intensity profiles exhibit a smooth $q$-dependent background. Thermal diffuse scattering (TDS) [4] arises from phonon-induced atomic vibrations. As temperature increases, the Debye–Waller factor [35] reduces Bragg peak intensity and redistributes it into a continuous background. To evaluate the contribution of TDS, we compared reciprocal-space slices at $H = 2$ measured at different temperatures. As shown in Fig. 2c and 2d, the diffuse scattering intensity remains essentially unchanged, indicating that TDS is not the dominant origin of the observed diffuse features, which instead arise from static displacements.

## APPENDIX A: EXPERIMENT DESCRIPTION

We used X-ray scattering to investigate the disorder in SGMZ. The synthesis of SGMZ crystals is described elsewhere [8]. The experiment was conducted using the Cornell High Energy Synchrotron Source (CHESS). At the QM2 instrument of CHESS, an X-ray beam at an energy of 15 keV is incident on the sample at a small angle ($\theta \approx 4°$). The pattern was recorded under two different temperatures, 115 K and 300 K. We cooled down the sample by using a cryojet. We used a 2D area detector to record the diffraction pattern. At each temperature, three rotational scans ($\chi$ = 88°, 90°, and 92°) were performed over 365°, with a step size of 0.1° and an exposure time of 0.1 s per step. By continuously rotating the sample and collecting 3651 diffraction images, each detector image corresponds to a curved slice of the Ewald sphere. These slices were then transformed into a complete three-dimensional reciprocal space map.

We reconstructed the full three-dimensional reciprocal space using an in-house data processing code that converts detector images into reciprocal space coordinates. Detector frames containing pixels with maximum intensities exceeding $5 \times 10^3$ counts were masked to avoid saturation artifacts. The resulting gaps were filled using intensity values from adjacent frames acquired at equivalent reciprocal space positions. Three scans collected at different sample orientations were then merged to eliminate missing regions caused by panel gaps in the detector and to achieve continuous reciprocal space coverage.

We applied a shear transformation matrix to convert the reciprocal space data from Cartesian coordinates ($Å^{-1}$) to reciprocal lattice units (r.l.u.). In the hexagonal system, the reciprocal lattice vectors form a non-orthogonal basis, and this transformation maps the orthogonal Cartesian grid onto the crystallographic (*H*, *K*, *L*) coordinate system, enabling direct indexing and comparison with Bragg reflections.

## APPENDIX B: Correlated distortions of atoms in the 4*f* orbits

The 4f orbit includes four sites located at $1: (1/3, 2/3, z)$, $2: (2/3, 1/3, z + 1/2)$, $3: (2/3, 1/3, -z)$, $4: (1/3, 2/3, 1/2 - z)$, with $z$ the free coordinate of the orbit and the same in every cell [26]. To generate disorder, we displace each site along $c$ by $\sigma_j \delta$ with $\sigma_j = \pm 1$, where $\mu = (\sigma_{\mu,1}, \sigma_{\mu,2}, \sigma_{\mu,3}, \sigma_{\mu,4})$ is the pseudospin vector. Grouping sites 1 and 2 into one pair, and sites 3 and 4 into the other generates a pair of displaced 2*d* orbits; each contributes the bracket of Eq. (3), the first multiplied by $\zeta = e^{2\pi i l z}$ and the second by $\zeta^{-1}$. A pair is polar when its two pseudospins have the same sign and antipolar when they are opposite.

The change between pseudospins of two different unit cells $\Delta\sigma_{\mu\nu,j} = \sigma_{\mu,j} - \sigma_{\nu,j}$ is 0 if both pseudospins are equal, +2 if the switch is from + to – and –2 if the switch is from – to +. We group the difference of pseudospins as (2,2|2,2), (2,2|-2,-2), (2,-2|2,-2), (2,-2|-2,2). All other combinations are additions of these four vectors: a change at site 1 alone is $(2,0 \mid 0,0) = 1/4\,[(2,2 \mid 2,2) + (2,2 \mid -2,-2) + (2,-2 \mid 2,-2) + (2,-2 \mid -2,2)]$. Table A1 lists the expected diffuse scattering intensity for the four pseudospin differences.

**TABLE A1.** The four changes that span the 4*f* orbit and the diffuse intensity each produces. “Each pair” refers to the two sites of one pair within a single unit cell. Entries are $|\Delta F_{\mu\nu}^{(4f)}|^2$ in units of $4f^2\sin^2(2\pi l\delta)$, with $\cos^2$ and $\sin^2$ evaluated at $2\pi lz$.

| $\boldsymbol{\Delta\sigma}$ | each pair | the two pairs | inversion | $l$ odd, $h - k = 3n$ | $l$ odd, $3n \pm 1$ | $l$ even, $3n$ | $l$ even, $3n \pm 1$ |
| --- | --- | --- | --- | --- | --- | --- | --- |
| (2,2\|2,2) | polar | alike | broken | $0$ | $12\sin^2$ | $16\cos^2$ | $4\cos^2$ |
| (2,2\|-2,-2) | polar | opposite | preserved | $0$ | $12\cos^2$ | $16\sin^2$ | $4\sin^2$ |
| (2,-2\|2,-2) | antipolar | alike | broken | $16\cos^2$ | $4\cos^2$ | $0$ | $12\sin^2$ |
| (2,-2\|-2,2) | antipolar | opposite | preserved | $16\sin^2$ | $4\sin^2$ | $0$ | $12\cos^2$ |

Table A1 summarizes the results separated by $l$ odd, $l$ even, and $h-k$. The measured intensity is largest at $l$ odd with $h - k = 3n$, and Table A1 indicates that such a ratio emerges for the last two differences, (2,-2|2,-2) and (2,-2|-2,2). In both cases, the difference is a pair of +2 and –2, which can only occur if, in both unit cells, each pair of atoms (12) and (34) is antipolar. Whether the two pairs are alike or opposite, and with them whether inversion survives, is not determined by these data. Because the two differ only through $\cos^2$ against $\sin^2$ of $2\pi lz$, separating them requires the dependence on $l$; both vanish at even $l$ with $h - k = 3n$. The measured intensities at $l = 14$ are weaker than those at $l = 15$, further corroborating non-polar unit cells.

Supplemental Material for

# Short-Range Correlated Disorder Revealed by X-ray Diffuse Scattering in Magnetoplumbite Gallate Single Crystals

*Hsiu-Kai Yang[1], Benjamin Z. Gregory[1,2], Yorick A. Birkhölzer[1], Mario Brützam[3], Suchismita Sarker[4], Christo Guguschev[3], Darrell G. Schlom[1,3,5], and Andrej Singer[1,5] **

*[1]Department of Materials Science and Engineering, Cornell University; Ithaca, NY 14853, USA*

*[2]Department of Physics, Cornell University; Ithaca, NY 14853, USA*

*[3]Leibniz-Institut für Kristallzüchtung, Max-Born-Straße 2, 12489 Berlin, Germany*

*[4]Cornell High Energy Synchrotron Source, Cornell University; Ithaca, NY 14853, USA*

*[5]Kavli Institute at Cornell for Nanoscale Science, Ithaca, NY 14853, USA*

*asinger@cornell.edu

## Note S1. Averaging the Metropolis simulations over independent realizations

A single realization produces speckle in the diffuse intensity: at each reciprocal-space point, the intensity fluctuates by as much as its mean, because it sums contributions from many uncorrelated domains with random phases. Averaging $N$ independent realizations reduces the relative fluctuation to about $1/\sqrt{N}$. We average 20 realizations, which reduces it to about 0.2. The number is a compromise set by computation time, and the remaining fluctuations are visible in the simulated profiles (Fig. 5b of the main text).

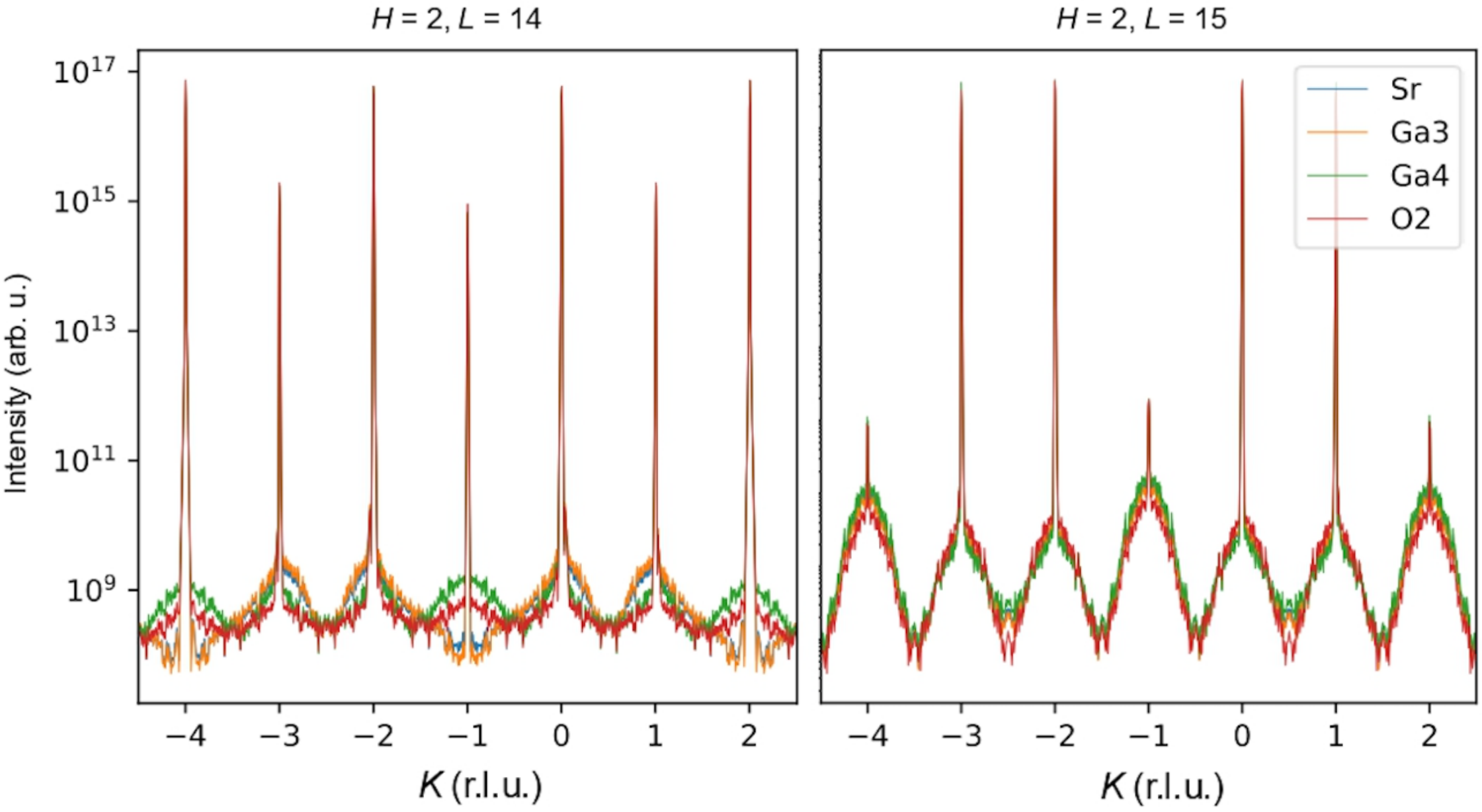

**Figure S1**. Simulated intensity profiles along $K$ at fixed $H=2$ for $L=14$ and $L=15$, comparing models in which Sr1, Ga3, Ga4, or O2 is displaced together with Ga2.

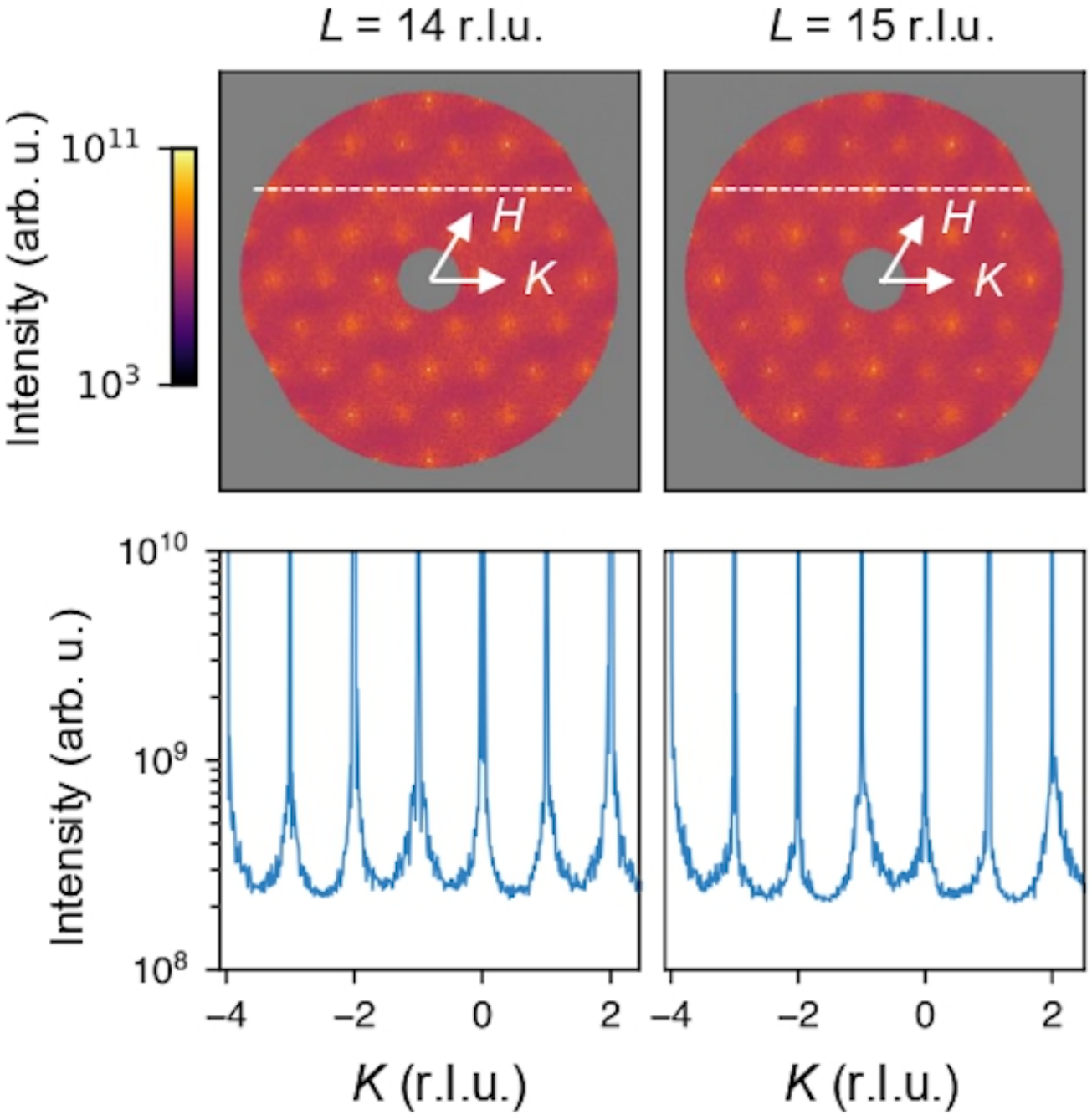

**Figure S2.** Simulated reciprocal-space maps at $L=14$ and $L=15$ for the correlated Mg/Zr substitution model, with the Ga2 displacements maintained. The lower panels show intensity profiles extracted along the dashed lines at fixed $H=2$.

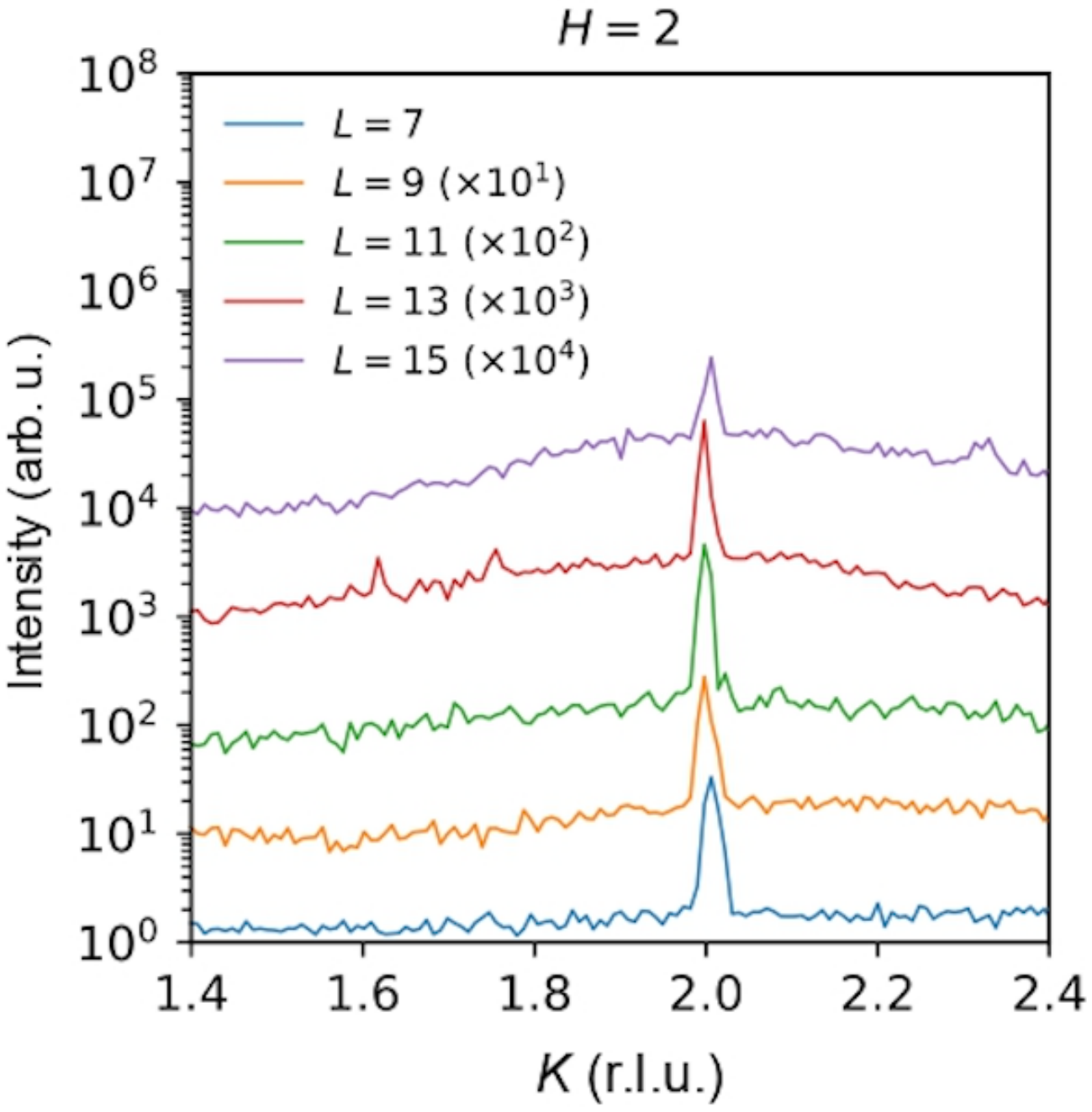

**Figure S3.** Intensity profiles along $K$ at fixed $H$=2 for $L$=7, 9, 11, 13, and 15. The profiles are multiplied by successive factors of 10 for clarity, as indicated in the legend.

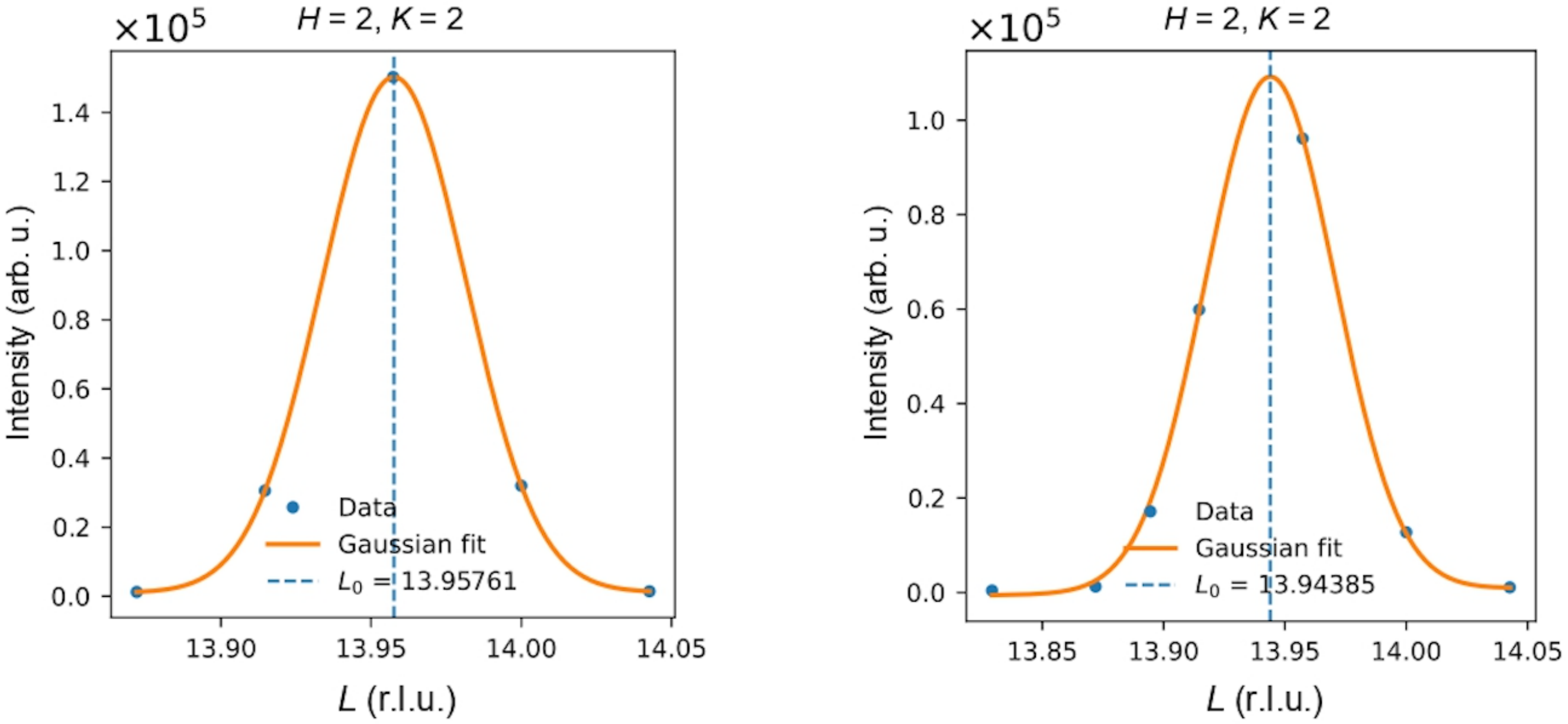

**Figure S4**. Intensity profiles along $L$ at fixed $H$=2 and $K$=2, measured at 115 K (left) and 300 K (right). The data were fitted using Gaussian functions, yielding peak positions of $L$=13.95761 at 115 K and $L$=13.94385 at 300 K.